\documentclass[aps, prx, 10pt, amssymb,amsmath,superscriptaddress,tightenlines,twocolumn,notitlepage] {revtex4-2}
\usepackage{graphicx}
\usepackage{amsmath}
\usepackage{amssymb}
\usepackage{bm}
\usepackage{hyperref}
\usepackage{tabularx}
\usepackage{multirow}
\usepackage{booktabs}
\usepackage{braket}
\usepackage{epstopdf}

\makeatletter
\DeclareRobustCommand{\r}{\ifmmode\expandafter\mathring\else\expandafter\@ring\fi}
\makeatother

\newcommand{\methodhead}[1]{\par\addvspace{2.2ex}\noindent{\Large\bfseries #1\par}\nobreak\vspace{0.8ex}}
\newcommand{\methodsubhead}[1]{\par\addvspace{1.4ex}\noindent{\large\bfseries #1\par}\nobreak\vspace{0.4ex}}
\newcommand{\reshead}[1]{\par\addvspace{1.8ex}\noindent{\large\bfseries #1\par}\nobreak\vspace{0.5ex}}
\newcommand{\subhead}[1]{\par\addvspace{0.8ex}\noindent\textbf{#1}\hspace{0.75em}\ignorespaces}

\begin{document}

\title{FUSED: An electron-density foundation model for large-scale materials}

\author{Ning Mao}
\email{Ning.Mao@cpfs.mpg.de}
\affiliation{Max Planck Institute for Chemical Physics of Solids, 01187, Dresden, Germany}

\author{Gen Zu}
\affiliation{Max Planck Institute for Chemical Physics of Solids, 01187, Dresden, Germany}

\author{Claudia Felser}
\affiliation{%
Max Planck Institute for Chemical Physics of Solids, 01187, Dresden, Germany}

\author{Yang Zhang}
\email{yangzhang@utk.edu}
\affiliation{Department of Physics and Astronomy, University of Tennessee, Knoxville, TN 37996, USA}
\affiliation{Min H.\ Kao Department of Electrical Engineering and Computer Science, University of Tennessee, Knoxville, Tennessee 37996, USA}

\begin{abstract} 
For large-scale materials, including twisted, incommensurate, and disordered systems, unit cells containing thousands of atoms make density functional theory computationally expensive and sometimes difficult even to reach self-consistency. Machine-learning electronic models have so far generally reached such cells one material at a time, whereas universal models have been benchmarked on small cells. To overcome this limitation, one needs a learned quantity that is sufficiently local to transfer from small cells to large ones, while still correcting the long-range electrostatics, together with a representation whose size is independent of the number of chemical elements. In this work, we introduce the Fully-relativistic Universal Site-resolved Electron Density (FUSED) model, a foundation model for the all-electron Kohn--Sham density in the site-resolved form, which we generate with the full-potential local-orbital code FPLO. The site-resolved density is local, unique, and well conditioned, and it fixes the long-range electrostatics exactly via its low-order multipole moments. A single radial basis, derived from the training densities themselves and independent of the basis set of the FPLO code, is shared across all elements and materials. This basis compresses the density to approximately 6\,kB per atom, so that the training set of 67k fully relativistic bilayer unit cells occupies 4.6\,GB. With the electron density inferred by the foundation model, a single non-self-consistent step reproduces the self-consistent bands of moir\'e, incommensurate and disordered structures with a mean error of 1.85\,meV.
\end{abstract}

\maketitle

\begin{figure*}[t]
\centering
\includegraphics[width=\textwidth]{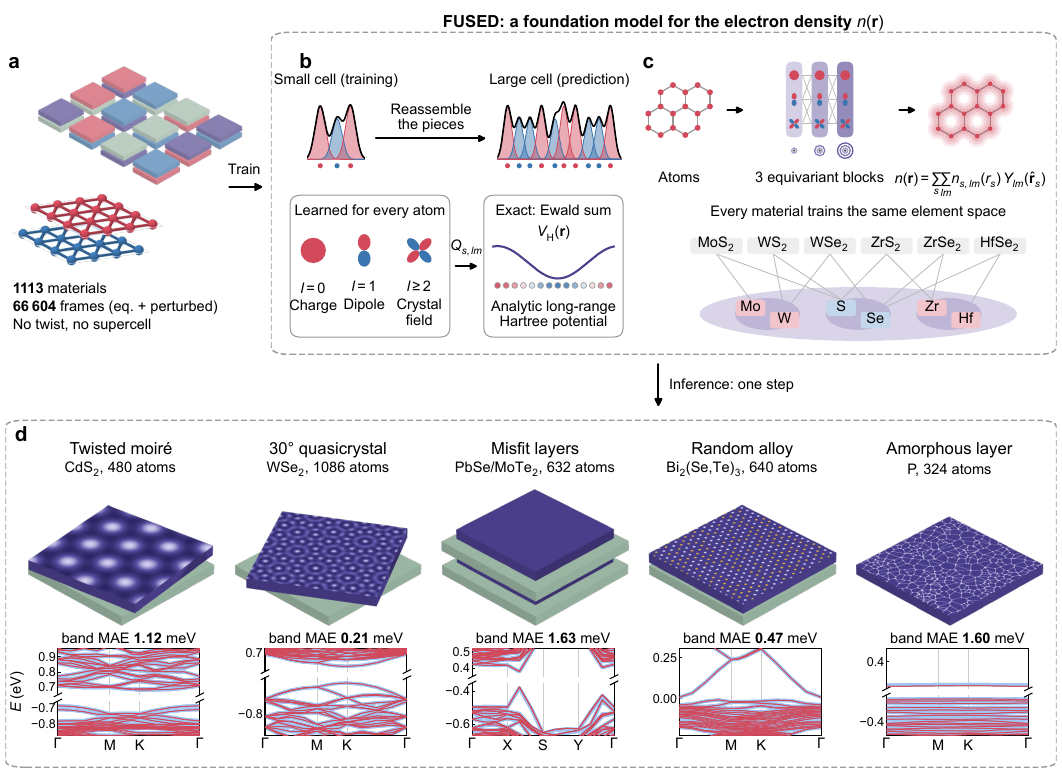}
\caption{FUSED foundation model for large-scale systems. \textbf{a}, The training set comprises 1113 layered materials, with 67k equilibrium and perturbed bilayer unit cells, excluding twisted structures and supercells. \textbf{b}, The density is expressed as a sum of local site contributions $n_s$. The network learns their components $l=0$ (charge), $l=1$ (dipole), and $l\ge2$ (crystal field), while the long-range Hartree potential is obtained exactly from their multipole moments $Q_{s,lm}$ through an Ewald sum. \textbf{c}, An equivariant network consisting of three blocks maps the atoms to the site contributions, with one element space learned from all materials (schematic). \textbf{d}, Large-scale systems are handled by one non-self-consistent FPLO step on the predicted density (1S-sparse): twisted CdS$_2$ ($17.86^\circ$), a 30$^\circ$ WSe$_2$ quasicrystal approximant, PbSe/MoTe$_2$ misfit layers, a Bi$_2$(Se$_{0.5}$Te$_{0.5}$)$_3$ random alloy, and an amorphous P layer.}
\label{fig:overview}
\end{figure*}

Machine-learning models of electronic structure are trained on structures small enough for density functional theory (DFT) and should predict the electronic structure of systems far beyond the reach of DFT~\cite{brockherde2017bypassing,li2022deep,gong2023general,zhong2023transferable,li2026efficient}. The most valuable targets are materials whose structural unit is intrinsically large, such as moir\'e superlattices, misfit layered compounds, quasicrystals, amorphous solids, and disordered alloys. So far, a separate model has been built for each material~\cite{bao2025transfer,li2026deephpack,mao2026interference}. A real-space Kohn--Sham Hamiltonian representation of twisted MoTe$_2$ reaches a band error of 1.3\,meV~\cite{li2026deephpack}. Among electron-density models $n(\mathbf r)$~\cite{brockherde2017bypassing,grisafi2019transferable,chandrasekaran2019solving,zepeda2021deep}, SALTED predicts the low-energy bands of twisted bilayers of graphene, hBN, MoS$_2$, TiS$_2$, and ZrS$_2$ with errors between 4 and 10\,meV, with a separate model trained for each material~\cite{lou2026long}. In contrast, foundation models trained across many materials~\cite{wang2024universal,zhong2024universal,zhong2026universal,yin2026advancing} have been quantitatively evaluated only on bulk crystals and small cells, which DFT itself handles routinely. The universal real-space DeepH model, which learns the Kohn--Sham potential $V(\mathbf r)$, obtains a mean valence-band error near 7\,meV on Materials Project crystals~\cite{jain2013commentary} without spin--orbit coupling~\cite{yuan2026deep}. The universal charge-density model EdenGNN reaches a mean band error of 102\,meV~\cite{li2026efficient}. Whether a single model can be both general and accurate for large-scale materials has remained untested.

Two obstacles stand in the way of a single model that is both general and scalable. The first is electrostatics. Most learned models are local: they infer their target (a Hamiltonian matrix element, or the value of $V(\mathbf r)$ or $n(\mathbf r)$ at a point) from the atoms within a finite cutoff radius~\cite{yuan2026deep,jorgensen2022equivariant,koker2024higher}. However, charge redistribution over large length scales builds up a Hartree potential that is set by the charge distribution of the entire cell. In a moir\'e superlattice, for instance, interlayer charge transfer varies from one local stacking to the next and modulates the band edges on the nanometer scale~\cite{lou2026long}. A local model that learns this potential along with short-range terms can reproduce it only if its training set already contains cells large enough to expose it. Such cells are expensive to generate, because the cost of a DFT calculation grows cubically with the size of the cell. The second obstacle is the size of the data. A density represented on a real-space grid is stored per unit volume rather than per atom, so the vacuum of a layered cell is stored in full. A Hamiltonian matrix grows with the square of the number of orbitals on each pair of atoms. For the tens of thousands of structures a foundation model needs, either target reaches the terabyte scale. On a real-space grid, the present training set would occupy about 0.6\,TB, and as Hamiltonian or density matrices it would occupy 1 to 2\,TB. The two obstacles reinforce each other. Within a fixed budget, every large cell added for the sake of the long-range potential takes the place of many small ones that would add chemical diversity.

In this work, we show that small, untwisted unit cells suffice when the learning target is chosen so that the long-range part need not be learned. 
We learn the all-electron Kohn--Sham density $n(\mathbf r)$ in the form in which FPLO constructs and iterates it, as a sum of site-resolved contributions~\cite{koepernik1999full} (Fig.~\ref{fig:overview}a,b). 
Because these contributions are constructed directly from the density matrix rather than fitted to the total density, they are unique and inherit the nearsightedness of the density matrix. Their low-order multipole moments are linear in the learned quantities and fix the long-range Hartree potential. FPLO therefore reconstructs this potential exactly by an Ewald sum, and the network does not need to learn it (Fig.~\ref{fig:overview}b). A single principal-component radial basis, derived from the training densities and shared by all elements and materials, makes the target well conditioned and compact, about 6\,kB per atom. The complete training set thus occupies 4.6\,GB, and our network is trained on a single APU in 162\,h (Methods). 
The size of the equivariant network is independent of the number of species, because all elements share one learned element space (Fig.~\ref{fig:overview}c).
Trained without any twisted structure, the model achieves a mean band error of about 1.5\,meV on bilayers and remains accurate for moir\'e superlattices, where the median band error is 1.2\,meV. It also applies to other large-scale materials, namely a 30$^\circ$ quasicrystal approximant, a misfit compound, a random alloy, and an amorphous layer, with band errors of 0.2 to 1.6\,meV (Fig.~\ref{fig:overview}d). 
Across moir\'e cells, the calculation started from the predicted density converges in a median of 13 iterations (mean 17), independent of cell size. The gain is largest where self-consistency is hard to reach: a PbSe/MoTe$_2$ misfit cell needs 16 iterations from the predicted density, while from a superposition of atomic densities it has still not converged after 100.

\begin{figure*}[t]
\centering
\includegraphics[width=\textwidth]{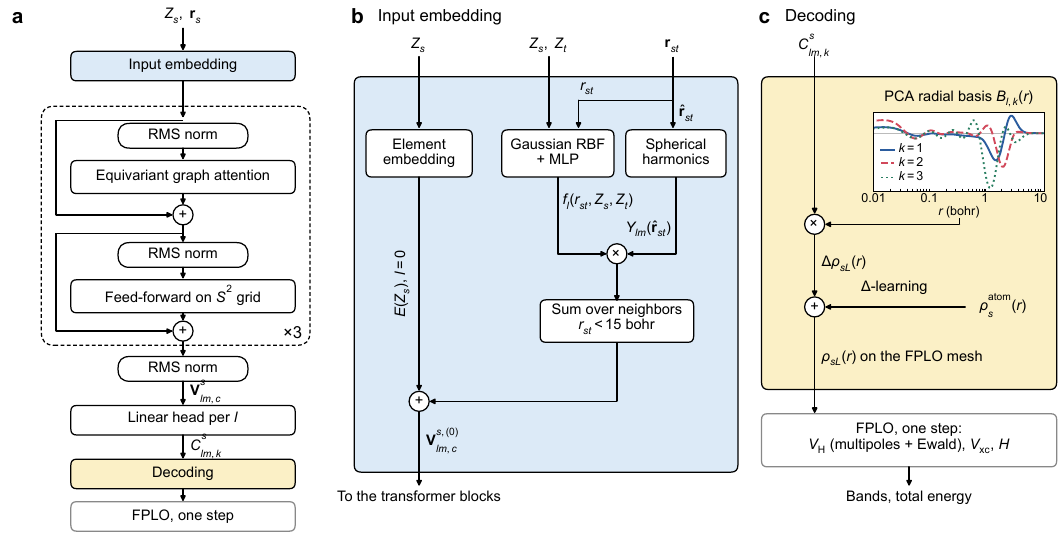}
\caption{\textbf{Network for the site-resolved density.} \textbf{a}, A network of the EquiformerV3 type: an input embedding, three transformer blocks (each containing equivariant graph attention and a feed-forward stage on a spherical grid, with residual connections), RMS normalization, and a single linear head per $l$, producing 32 coefficients for every $(l,m)$ channel ($l\le4$, 256 channels). \textbf{b}, Input embedding [Eq.~\eqref{eq:embed}]: an element embedding in the $l=0$ channel plus learned radial functions times spherical harmonics of the bond directions, summed over the neighbors within 15\,bohr. \textbf{c}, Decoding: the coefficients multiply a PCA radial basis (three $l=0$ functions shown), and the result is added to the free-atom density. FPLO then builds the potential and the Hamiltonian in one step.}
\label{fig:arch}
\end{figure*}

\reshead{Site-resolved density as the learning target}

The all-electron Kohn--Sham density $n(\mathbf r)$ fixes the Hartree and exchange--correlation potentials, so a predicted density yields the Hamiltonian, the bands and the total energy through a single diagonalization.
What is learned depends on how the code represents $n(\mathbf r)$. We use FPLO, an all-electron full-potential code that treats core and valence electrons on the same footing, without pseudopotentials or shape approximations for the potential. It expands the Kohn--Sham states in a minimal basis of numerical local orbitals centered on the sites and made strictly compact by a confining potential~\cite{koepernik1999full}. Then, the density is a sum of one-center and two-center contributions, each expressed as a product of two atom-centered functions weighted by the density matrix (Methods). Each one-center term is assigned to its site, and each two-center term is split between its two sites by a smooth weight function of the position along the bond. Collecting all contributions yields the site-resolved density (Fig.~\ref{fig:overview}b) \begin{equation}
n(\mathbf r)=\sum_{\mathbf R,s}\sum_{L}n_{sL}\big(|\mathbf r-\mathbf R-\mathbf s|\big)\,Y_L\big(\widehat{\mathbf r-\mathbf R-\mathbf s}\big),
\label{eq:site}
\end{equation}
where $s$ indexes the cell sites, $\mathbf R$ runs over lattice vectors, and $L=(l,m)$. This representation has two direct consequences. First, for a given density matrix and partition rule, each $n_{sL}$ is uniquely determined without fitting, so the learning target is unambiguous. Second, because FPLO keeps the density in this form throughout its self-consistent cycle, predicted radial functions $\rho_{sL}(r)=r^2n_{sL}(r)$ can be written back into the code and applied directly. The density is a field rather than a set of matrix elements, so the learning target is not tied to a basis convention, and the orbitals of FPLO may be adapted to each site and recomputed as the density changes. A model of the Hamiltonian is tied to one fixed basis convention, since each matrix element is defined only relative to that basis.

Machine-learning models have also been trained on the output of other codes, such as  VASP~\cite{jorgensen2022equivariant,koker2024higher,li2026efficient}, SIESTA~\cite{febrer2025graph2mat,yuan2026deep} and FHI-aims~\cite{lewis2021learning,lou2026long}, which represent the density in a different way. For large systems, the site-resolved density of FPLO has three advantages over these representations.

\subhead{Nearsightedness.} Because the basis orbitals are strictly confined and each two-center term is shared only between its two sites, $n_s$ depends exactly on a finite set of density-matrix elements, namely those connecting $s$ with the sites whose orbitals overlap its own. 
These elements follow from the Hamiltonian of the whole system, but by the nearsightedness of electronic matter their response to changes of the potential far away decays with distance, exponentially in insulators and in metals at finite electronic temperature~\cite{kohn1996density,prodan2005nearsightedness}. Each $n_s$ is therefore a well-defined local object, set by the environment of its site, and a local perturbation such as a defect or a change of stacking alters the nearby $n_s$. This locality matches the structure of a graph neural network, in which each site is a node that collects information from its neighbors within a cutoff and returns one $n_s$. It also justifies assembling the density of a large cell from pieces learned on small ones (Fig.~\ref{fig:overview}b).

\subhead{Equivariant channels.} Under rotations about site $s$, the $2l+1$ components $n_{sL}$ of a given $l$ transform as the irreducible representation $l$ of SO(3). These are the channels in which an SE(3)-equivariant graph attention network represents its features (Fig.~\ref{fig:overview}c), so the network outputs $n_{sL}$ directly, channel by channel, with the rotational symmetry built in. We learn the deformation $\Delta\rho_{sL}=\rho_{sL}-\rho^{\rm atom}_{s}\,\delta_{l0}$ relative to the spherical free-atom density $\rho^{\rm atom}_s=r^2n^{\rm atom}_s$. The superposition of $n^{\rm atom}_s$ over all sites is $n_{\rm atom}$. Its $l=0$ channel accounts for radial redistribution and charge transfer, $l=1$ for local polarization, and $l\ge2$ for the aspherical charge arising from orbital anisotropy and crystal fields (Fig.~\ref{fig:overview}b).

\subhead{Long-range electrostatics.} FPLO splits the Hartree problem by site~\cite{koepernik1999full}. From each $n_{sL}$, it subtracts a Gaussian with the same multipole moment 
\begin{equation}
Q_{sL}=\int_0^\infty r^{\,l}\,\rho_{sL}(r)\,dr ,
\label{eq:multipole}
\end{equation} 
so that the remainder has a short-ranged potential, and it sums the Gaussians by an Ewald method (Fig.~\ref{fig:overview}b and Methods). Consequently, the long-range Hartree potential of a predicted density is fixed by the moments $Q_{sL}$ and computed exactly by the solver rather than learned. Across a moir\'e cell, it is dominated by the site charges ($l=0$) and dipoles ($l=1$). Because each $Q_{sL}$ is a linear functional of $\rho_{sL}$, constraints such as charge neutrality can be imposed exactly by projection. However, the moments themselves must still be predicted from the local environment, because in polar bilayers the interlayer charge transfer and the dipoles arising from it vary with stacking domains~\cite{lou2026long}.

\begin{figure*}[t]
\centering
\includegraphics[width=\textwidth]{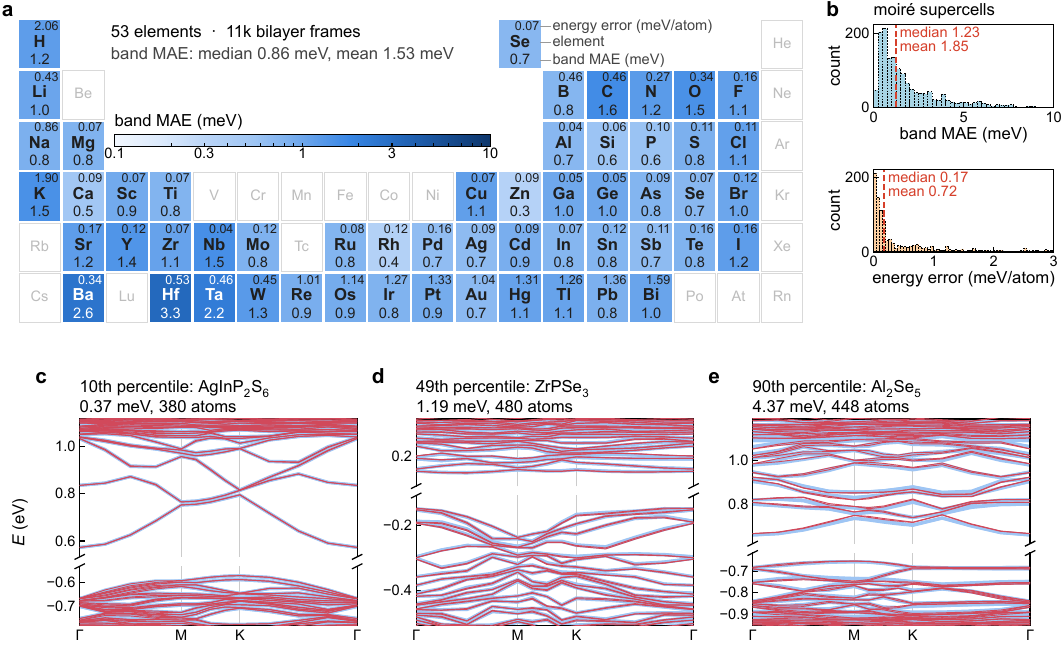}
\caption{\textbf{Band and energy accuracy.} Band MAE within a 6\,eV window around the Fermi level (bilayers) or across the 80 bands closest to the gap (moir\'e; Methods), together with the total-energy error per atom. \textbf{a}, Element-resolved band MAE over 11k equilibrium bilayer frames belonging to 1113 materials (median taken over those materials in which each element appears); numbers at the corners denote energy errors (meV/atom); outlined symbols mark elements absent from the frames. \textbf{b}, Histograms of the band MAE (upper panel) and of the energy error (lower panel) for the moir\'e cells of Table~\ref{tab:bilayer}; dashed lines indicate medians. \textbf{c}--\textbf{e}, Band structures of moir\'e cells located at the 10th, 50th and 90th percentiles of the band MAE distribution. Blue, self-consistent reference. Red, 1S-sparse.}
\label{fig:ptable}
\end{figure*}

\begin{table}[t]
\caption{\textbf{Accuracy on bilayers and moir\'e superlattices.} Band MAE and total-energy error per atom from 1S-NSCF and 1S-sparse, as in Fig.~\ref{fig:ptable}. Bilayers: equilibrium frames of all materials, compared with the same step from the converged density. Moir\'e: twisted supercells, none of which enters the training set, compared with the self-consistent solution.} 
\label{tab:bilayer}
\begin{ruledtabular}
\begin{tabular}{lcccccc}
 & & & \multicolumn{2}{c}{Band MAE} & \multicolumn{2}{c}{$|\Delta E|$} \\
 & & & \multicolumn{2}{c}{(meV)} & \multicolumn{2}{c}{(meV/atom)} \\
 & Structures & Materials & Mean & Median & Mean & Median \\
\hline
Bilayer & 10\,910 & 1113 & 1.53 & 0.86 & 0.60 & 0.14 \\
Moir\'e &  1442 &  444 &  1.85 &  1.23 & 0.72 & 0.17 \\
\end{tabular}
\end{ruledtabular}
\end{table}

\reshead{Model architecture}

Our aim is one foundation model for different elements and materials. Previous kernel models of the atom-centered density~\cite{grisafi2018symmetry,lewis2021learning,lou2026long} are element-specific in two ways. The descriptor is fixed rather than learned, and it distinguishes species by a separate block for every pair of neighbor species. The regression is done per element, with separate reference environments and weights for every central species~\cite{lewis2021learning}. For a single material, this scheme is efficient and achieves good accuracy with only tens to hundreds of training structures. 
However, both become limiting across many elements. First, without compression, the descriptor grows as the square of the number of species $S$: its invariant ($\lambda=0$) component alone contains $S^2n_{\max}^2(l_{\max}+1)$ entries, approximately $6\times10^{5}$ for 50 elements when $n_{\max}=l_{\max}=6$~\cite{lou2026long}. 
Second, nothing is shared between central species, so what is learned for one element does not inform the others. We therefore replace the fixed descriptor by a learned one. Each element is encoded by a learned embedding vector, which sets the initial features of a site and, along with the embedding of each neighbor, determines the learned radial functions of its bonds (Methods). The features therefore have the same size for any $S$, and a single set of weights, including the output layer, serves all elements, so that what is learned for one element also informs chemically similar ones (Supplementary Fig.~S1).

\subhead{Radial compression.} For every $l$, we stack the radial functions $\Delta\rho_{sL}$ of all training frames, sites, elements and $m$ components into one matrix (Methods). 
Its leading 32 right singular vectors $B_{l,k}(r)$ form the radial basis, so that \begin{equation}
\Delta\rho_{sL}(r)\simeq s_l\sum_{k=1}^{32}C^{s}_{L,k}\,B_{l,k}(r),
\label{eq:pca}
\end{equation} 
with a global scale $s_l$ per $l$. The truncation trades a small, controlled representation error, $3.9\times10^{-4}$ relative for $l=0$, for a compact target comprising 32 coefficients per channel. Unlike the orbital basis of FPLO, which is adapted to each site and recomputed during the self-consistent cycle, the radial basis is fixed and shared by all elements and materials, so the $k$th coefficient has the same meaning at every site and a single output layer serves all elements. The basis functions are smooth, so any predicted set of coefficients decodes to a smooth radial function, and the network does not have to learn smoothness from the data. The basis is also orthonormal in the metric $\langle f,g\rangle=\int f g\,r^2dr$, in which the Gram matrix is the identity for every site and $l$. However, in the metric $\int n_f n_g\,r^2dr$ of the density itself, the same basis has Gram condition numbers of $10^{5}$--$10^{10}$, for which training does not converge.

\subhead{Network.} We predict the coefficients of Eq.~\eqref{eq:pca} with an SE(3)-equivariant graph attention network built on the EquiformerV3 backbone~\cite{liao2026equiformerv3} (Fig.~\ref{fig:arch}). 
The input embedding and three transformer blocks form a learnable descriptor that replaces the fixed one, and a linear head replaces the kernel regression. The descriptor and the head are trained together (Methods). Because the basis is orthonormal, the loss is a sum of independent coefficient errors over sites, and we train the 7.5 million parameters by stochastic gradient descent on random batches of frames. Each block passes information between neighboring sites that already carry information about their own neighbors. 
After three blocks, the features of a site therefore encode many-body correlations extending beyond the two- and three-body terms present in fixed descriptors. 
The receptive field grows to 25--30\,bohr, identically for untwisted and twisted cells, without requiring a separate long-range descriptor (Fig.~\ref{fig:overview}c).

\subhead{Using the predicted density.} The predicted coefficients are decoded, projected onto zero net charge and added to the atomic reference, $n_{\rm inj}=n_{\rm atom}+\Delta n$, from which FPLO builds the potential, including the long-range Hartree part, and the Hamiltonian in one step (Methods). SCF-cold and SCF-warm denote full self-consistent calculations started from the superposition of atomic densities (FPLO's default) and from $n_{\rm inj}$, respectively. 1S-NSCF denotes the single non-self-consistent step from $n_{\rm inj}$ with dense diagonalization for all eigenstates, and 1S-sparse denotes the same step with a shift-and-invert solver for the few eigenstates closest to a chosen energy.

\begin{figure}[t]
\centering
\includegraphics[width=\columnwidth]{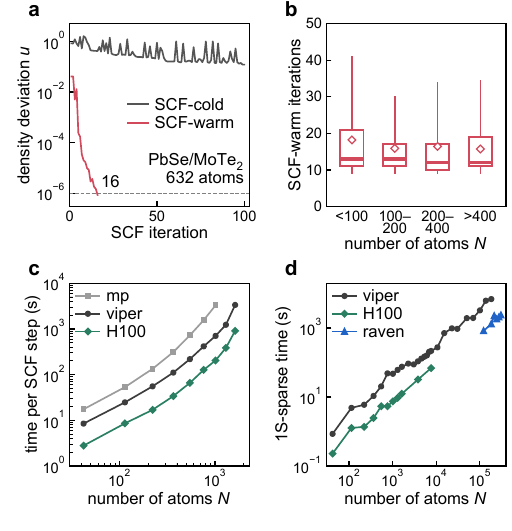}
\caption{\textbf{Self-consistent starts and computational cost.} \textbf{a}, Deviation of the density $u$ per iteration for a 632-atom PbSe/MoTe$_2$ misfit cell, SCF-cold and SCF-warm; the convergence threshold is indicated by the dashed line. \textbf{b}, SCF-warm iterations of moir\'e cells by number of atoms $N$ (box, 25--75\,\%; whiskers, 5--95\,\%; thick line, median; diamond, mean). \textbf{c}, Wall time per self-consistent step for twisted MoTe$_2$ on two mp nodes (256 cores), four viper nodes (512 cores) and one H100 GPU. \textbf{d}, 1S-sparse time for the eigenvalue near the Fermi level at $\Gamma$, on one viper node (128 cores), on one H100 and on 64 raven nodes (4608 cores), for twisted cells and nanoribbons up to 304\,800 atoms. 
The mp, viper and raven nodes (Supplementary Table~S4) and the solvers are described in Supplementary Note~4.}
\label{fig:scf}
\end{figure}

\reshead{Accuracy of the foundation model}

We train the model on fully relativistic (four-component) FPLO PBE densities of 1113 layered materials in bilayer unit cells, 67k frames in total, with no twisted structures or supercells (Methods). Of these frames, 11k are equilibrium structures and 56k are perturbed structures. The perturbed structures are included to cover the distorted local environments of relaxed moir\'e cells, so we evaluate the bands and energies on the equilibrium frames only. These frames also enter training (Methods), and the moir\'e cells below serve as the independent test. On the equilibrium frames, the predicted densities yield a band MAE of 1.53\,meV (median 0.86\,meV) within a 6\,eV window centered at the Fermi level, and a total-energy error of 0.60\,meV/atom (median 0.14\,meV/atom). Both are evaluated by 1S-NSCF from $n_{\rm inj}$ and compared with the same step from the converged density. Resolved by element (Fig.~\ref{fig:ptable}a), the band MAE of most elements lies between 0.7 and 1.5\,meV, and the energy error of most elements lies between 0.07 and 1.3\,meV/atom (Supplementary Note~2).

Although no twisted structure is included in the training set, the model generalizes to moir\'e superlattices. For twisted bilayers formed from the six dichalcogenides MX$_2$ (M = Mo, W; X = S, Se, Te) at 13.17$^\circ$, the band MAE lies between 0.89\,meV (WTe$_2$) and 1.19\,meV (WS$_2$). To test transferability more broadly, we construct twisted bilayers from parallel (AA) stacking and relax them with VASP at the PBE+D2 level. For materials whose layer is not invariant under a rotation by 180$^\circ$, we also build antiparallel (H-type) cells by rotating the top layer by a further 180$^\circ$. The local stackings in these H-type cells do not even appear in the training set.
This gives 1442 moir\'e supercells of 444 materials (Methods), for which we compare the 1S-sparse bands with the self-consistent solution, using the 80 bands nearest the gap (Methods). The median band MAE is 1.23\,meV and the mean is 1.85\,meV (Table~\ref{tab:bilayer}). The total energy of the injected density lies 0.17\,meV/atom (median; mean 0.72\,meV/atom) from the converged value  for the VASP-relaxed structures. Figure~\ref{fig:ptable}c--e presents the bands of cells at the 10th, 50th, and 90th percentiles of this distribution.

\reshead{Self-consistent calculations and computational cost}

We next use the predicted density as the starting point for a full self-consistent calculation (Fig.~\ref{fig:scf}). For a 632-atom PbSe/MoTe$_2$ misfit cell, with the same input, hardware (512 CPU cores) and threshold ($u<10^{-6}$), SCF-warm converges in 16 iterations, while SCF-cold remains unconverged even after 100 iterations (Fig.~\ref{fig:scf}a). 
Across the moir\'e cells, the number of SCF-warm iterations does not grow with the cell size. Its median is 13 below 100 atoms and 12 above 400 atoms (Fig.~\ref{fig:scf}b).
A single iteration costs the same from either start, so the saving lies entirely in the number of iterations. The cost of an iteration depends on the hardware (Fig.~\ref{fig:scf}c). For twisted MoTe$_2$ with 1626 atoms, one self-consistent step takes 3346\,s on 512 CPU cores and 911\,s on one NVIDIA H100 GPU. When only the states near a given energy are needed, 1S-sparse replaces the dense eigenproblem by a sparse one for a few eigenstates, whose cost grows roughly linearly with atom count (Fig.~\ref{fig:scf}d).

Up to about 8000 atoms, one H100 GPU is 3 to 9 times faster than 128 CPU cores. For larger systems, the LU factors no longer fit in the 80 GB of GPU memory, and this advantage disappears (Supplementary Note~4).
For a nanoribbon of 182\,880 atoms (7.7 million basis functions), computing the eigenvalue near the Fermi level takes 6936\,s on 128 cores, with a peak memory of 2.1\,TiB. With a distributed solver on 4608 cores, the same computation takes 1317\,s, and a system of 304\,800 atoms (12.8 million basis functions) takes 2371\,s.

\reshead{Limitations}

Because it is trained only on small bilayer unit cells in different stackings, our foundation model is cheap to build and still accurate across a broad range of materials. Our method still has some limitations. First, the training set contains only bilayer unit cells in various stackings. This is sufficient for systems with weak or moderate interlayer charge transfer, such as twisted transition-metal dichalcogenides (band MAE: 0.89--1.19 meV). It is not enough for misfit compounds with strong interlayer charge transfer, where the band MAE reaches 29 meV for the 632-atom PbSe/MoTe$_2$ cell. Fine-tuning the model on 85 small cells that contain more local stackings of the large systems in Fig.~\ref{fig:overview}d reduces this error to 1.6 meV and that of the random alloy from 2.0 to 0.5 meV. The bands in Fig.~\ref{fig:overview}d are computed with this fine-tuned model. For the 324-atom amorphous layer, the relaxation makes the local geometry of the supercell entirely different from that of the original unit cell. Including fragments of this geometry in the fine-tuning reduces the band MAE from 13.4 to 1.6 meV.
Second, in some materials, relaxation of the twisted cell forms bonds between the two layers, such as Cu--X bonds in the copper halides Cu$X$ ($X$ = Cl, Br, I) or H$_2$ molecules across the interface in the hydrides $M$H$_2$Te$_2$ ($M$ = Ca, Sr, Ba). Such interlayer bonding lies outside the training set and leads to inaccurate bands, so we exclude these materials from this work.
Third, the sparse solver computes only eigenvalues near a reference energy inside the gap. Moir\'e metals have no gap and would require costly dense diagonalization, so they are likewise excluded.

 \reshead{Discussion} 
We have shown that FUSED, a single foundation model of the electron density, serves two purposes in large-scale layered materials. One non-self-consistent step gives bands and total energies at meV accuracy, and the same density shortens the self-consistent cycle. Because FPLO constructs the site-resolved density from the density matrix, the learning target is unique and local, and the long-range Hartree potential is recovered exactly from linear multipole moments. A learned representation whose size does not depend on the number of species replaces fixed, species-resolved descriptors, so that one network covers 1113 materials and 53 elements. Trained on bilayer unit cells alone, the model reaches a mean band error of 1.5\,meV for bilayers and a median of 1.2\,meV on 1442 moir\'e cells.

The slow convergence of SCF-cold in large cells (Fig.~\ref{fig:scf}a) originates from a metallic, non-convergent stage of the iterations. This stage becomes longer as the cell grows and the moir\'e bands flatten. The saving from SCF-warm should therefore grow with the size of the cell. Combined with the sparse solver, which reaches 182\,880 atoms on 128 cores and 304\,800 atoms on 4608 cores, the predicted density gives access to the electronic structure of moir\'e superlattices, misfit compounds, alloys and amorphous layers.

\bibliography{moire_MoTe}

\methodhead{Methods}

\methodsubhead{Neural-network architecture} 
\subhead{Radial compression.} 
The radial functions of Eq.~\eqref{eq:site} are defined on per-site meshes with different extents, so we first interpolate each $\Delta\rho_{sL}$, by a cubic spline in $\ln r$, onto a common logarithmic grid of 160 points between $10^{-3}$ and 12\,bohr. 
The matrix used to obtain the basis of Eq.~\eqref{eq:pca} is uncentered and weighted by the metric $\int fg\,r^2dr$. Because $\rho=r^2n$, the metric $\int fg\,r^2dr$ acts on the density as $\int n_f n_g\,r^6dr$ and therefore emphasizes the bonding and interlayer region, 2--4\,bohr from the nucleus, rather than the core.

\subhead{Input embedding.} 
We initialize the features from the element of the site and the positions of its neighbors $t$ within $r_c=15$\,bohr, 
\begin{equation}
\begin{split}
V^{s,(0)}_{lm,c}={}&\delta_{l0}\,E_c(Z_s)\\
&+\frac{1}{\bar N}\sum_{t}u(r_{st})\,f_{l,c}(r_{st},Z_s,Z_t)\,Y_{lm}(\hat{\mathbf r}_{st}).
\end{split}
\label{eq:embed}
\end{equation} 
Here, $E(Z)$ is a learned embedding of the element, $f_{l,c}$ is a multilayer perceptron acting on 64 Gaussians of the distance and on embeddings of $Z_s$ and $Z_t$, $u$ is a polynomial envelope that vanishes at $r_c$, and $\bar N=67$ is the mean number of neighbors. The radial functions $f_{l,c}$ are learned and depend on both species and on $l$, so each pair of elements has its own radial resolution. 
Because the species of a neighbor appears only through its embedding, $V^{(0)}$ has $256\times25=6400$ components regardless of the number of elements.

\subhead{Transformer blocks.} 
Each of the three blocks consists of an attention step between sites and a feed-forward step on each site, with pre-normalization and residual connections (Supplementary Note~1). 
In the attention step, the message from a neighbor is a Clebsch--Gordan product of the features with the spherical harmonics of the bond direction. Because $V^{(0)}$ already includes the harmonics for all bonds of a site, summing these messages over neighbors produces products of pairs of bonds, and with them the bond angles. The feed-forward step evaluates the features on a grid on the sphere and applies a pointwise nonlinearity, which multiplies a site's angular channels with one another and produces four-body and higher-order products. 
The residual connections retain the two-body terms, and since neighbors exchange their own features, each block incorporates the environments of the neighbors. A final RMS normalization divides by a single invariant scale per site. The features supplied to the head therefore include two-body, three-body, and higher-body terms together with neighbor environments. 
Their range grows from block to block, while their dimension remains 6400. With learned weights, the network keeps the combinations that are useful for the density and compresses them into 256 channels.

\subhead{Output head and equivariance.} 
One linear layer per $l$, shared over $m$ and over all elements, maps the features to the coefficients, 
\begin{equation}
C^{s}_{lm,k}=\sum_{c}W_{l,kc}\,V^{s}_{lm,c}.
\label{eq:head}
\end{equation} 
The network is equivariant because each feature satisfies $\mathbf V^s_{l,c}\to D^l(\mathcal R)\,\mathbf V^s_{l,c}$ under a rotation $\mathcal R$, and every operation preserves this transformation rule, so the coefficients rotate with the structure, $\mathbf C^{s}_{l,k}\to D^{l}(\mathcal R)\,\mathbf C^{s}_{l,k}$, just as the target does. This property holds exactly for the embedding, the attention step, and the head, and up to the aliasing of the finite spherical grid for the feed-forward step. Inversion is not enforced (Supplementary Note~1).

\subhead{Training.} 
The loss is a weighted sum over $l$ of the relative mean-squared errors of the coefficients, $\mathcal L=\sum_l w_l\,\|\mathbf C^{\rm pred}_l-\mathbf C^{\rm ref}_l\|^2/\|\mathbf C^{\rm ref}_l\|^2$. For $l=0,\dots,4$, the weights are $w_l=1,\ 5.0\times10^{-3},\ 3.8\times10^{-3},\ 2.8\times10^{-3},\ 2.3\times10^{-3}$, so the training concentrates on the $l=0$ channel. This channel contains the site charges, which set the long-range potential through Eq.~\eqref{eq:multipole}. 
Our model is trained for 179 epochs on a single AMD Instinct MI300A APU, 162\,APU-h in total. The bilayer structures are all used for training, so their errors measure how well the model fits its training data. The moir\'e cells are held out entirely. None of them is seen during training, and they are used only to test the trained model. 
The reference is the converged DFT solution, obtained with SCF-cold for the bilayers and with SCF-warm for the moir\'e cells. Both converge to the same self-consistent solution. For the bilayers, which contain few atoms, 1S-NSCF yields all bands from the predicted density. We take all band energies within a 6\,eV window centered at the reference Fermi level, remove a single rigid shift common to valence and conduction bands, and report the mean absolute deviation as the band MAE. For the moir\'e cells, only the 80 bands nearest the gap are diagonalized and compared with the reference.

\methodsubhead{Structures and lattice relaxation} 
\subhead{Selection of materials.} 
The training materials are taken from the database of theoretically twistable two-dimensional materials of Ref.~\cite{jiang2026twistable}, which lists 1629 monolayers (61 semimetals and 1568 insulators). 
We keep the non-magnetic materials for which a monolayer structure with a verified layer group is available and which contain no lanthanides, actinides or magnetic 3d elements (V, Cr, Mn, Fe, Co, and Ni). 
This gives 1113 materials, which contain 53 elements: H, Li, B, C, N, O, F, Na, Mg, Al, Si, P, S, Cl, K, Ca, Sc, Ti, Cu, Zn, Ga, Ge, As, Se, Br, Sr, Y, Zr, Nb, Mo, Ru, Rh, Pd, Ag, Cd, In, Sn, Sb, Te, I, Ba, Hf, Ta, W, Re, Os, Ir, Pt, Au, Hg, Tl, Pb, and Bi.

\subhead{Bilayer structures.} 
For each material, a bilayer unit cell is constructed by stacking two copies of the monolayer, using the monolayer's in-plane lattice constant and including at least 20\,$\mathring{\mathrm A}$ of vacuum along $z$. 
The stackings comprise high-symmetry registries (AA, AB, BA, saddle point) and random lateral shifts of the top layer. 
For every stacking, the interlayer distance and the $z$ coordinates are relaxed with VASP~\cite{kresse1996efficient} at the PBE+D2 level~\cite{perdew1996generalized,grimme2006semiempirical}. 
If this relaxation leads to bonding across the van der Waals gap, the interlayer separation is instead set from the van der Waals radii of the atoms facing each other. These relaxed stackings serve as the equilibrium frames. Each perturbed frame is obtained from an equilibrium stacking by applying a rigid displacement of the top layer along $z$, after which Gaussian random perturbations are imposed on all atoms with a standard deviation of $\sigma\in\{0.03,0.05,0.07,0.085,0.10\}$\,$\mathring{\mathrm A}$. The displacement $\delta z$ is sampled uniformly from $[-0.1,0.1]$\,$\mathring{\mathrm A}$ and is shared by all frames belonging to that stacking. 
A typical material contributes 10 equilibrium and 50 perturbed frames, and the data set contains 66\,604 frames from the 1113 materials. The target consists of site-resolved density coefficients, specifically 25 angular channels each with 32 principal components, hence about 6\,kB per atom, rather than the density on a real-space grid or the Hamiltonian matrix. The complete training set of 66\,604 structures ($7.9\times10^5$ atoms) therefore occupies 4.6\,GB and fits in the memory of a single workstation. The same structures represented on a uniform real-space grid would need roughly two orders of magnitude more storage. The size of such a grid grows with the volume, not with the number of atoms, and more than 80\,\% of the volume of these cells is vacuum. At a spacing of 0.075\,$\mathring{\mathrm A}$, a typical frame with 12 atoms and 490\,$\mathring{\mathrm A}^3$ contains about $1.2\times10^6$ grid points, 9\,MB in binary form, which corresponds to about 0.6\,TB for the entire set.

\subhead{Moir\'e supercells.} 

We construct twisted homobilayers of two types. Parallel (R-type) cells are obtained by twisting the AA-stacked bilayer of each material. Antiparallel (H-type) cells are obtained by rotating the top layer of a parallel cell by a further 180$^\circ$. For each material, we search for commensurate supercells with a strain of at most 1\,\%, a twist angle between 1$^\circ$ and 22$^\circ$, and fewer than 500 atoms, and keep up to two such cells. 
This gives two twist angles for 374 materials and a single twist angle for 70 materials, i.e., 818 R-type structures. For 194 of them, the rotated top layer is equivalent to the original one, so the H-type cell coincides with the R-type cell, leaving 624 distinct H-type structures. Among them, 1083 structures reach full convergence, while 359 relax into incorrect configurations, owing to the overestimated binding energy of the D2 van der Waals correction and unreasonable initial geometries.
The moir\'e supercells are built from a subset of the bilayer materials, namely insulators that are labeled stable in Ref.~\cite{jiang2026twistable} and whose layers are nonpolar. The bilayer training set, in contrast, contains both polar and nonpolar layers, as well as semimetals. A richer training set with more local stackings of polar layers would allow the model to learn these effects as well, but it requires considerably more training data. Therefore, we restrict the moir\'e test to nonpolar layers.

\subhead{Force-field and DFT relaxation.} 
Because lattice relaxation changes the moir\'e bands substantially~\cite{mao2024transfer,wang2023fractional,jia2024moire}, each supercell is first relaxed with a machine-learned interatomic potential at fixed cell with all coordinates free (force threshold 0.02\,eV/$\mathring{\mathrm A}$). This potential, which will be reported separately, is trained on VASP PBE+D2 energies and forces from the bilayers and from moir\'e supercells. The pre-relaxed structures are then relaxed with VASP (PBE+D2, $\Gamma$ point, fixed cell, all coordinates free, plane-wave cutoff 1.1--1.3 times the largest default cutoff of the pseudopotentials, EDIFF $=10^{-4}$\,eV, force threshold 0.02\,eV/$\mathring{\mathrm A}$, at most 150 ionic steps). 
Supercells whose layers start too close are rebuilt with the top layer lifted before the relaxation. A relaxed cell is considered to retain a van der Waals gap if the shortest distance between atoms of different layers is at least 1.3 times the sum of their covalent radii. 
All cells are used to evaluate the band MAE, whereas only the fully relaxed cells are used for the energy comparison.

\methodsubhead{Electronic-structure calculations} \subhead{Site-resolved density.} 
FPLO expands the Kohn--Sham states in a minimal basis of numerical local orbitals $\phi_{ai}(\mathbf r)=\phi_{al}(r)\,Y_{L}(\hat{\mathbf r})$ centered on the sites $a$~\cite{koepernik1999full}. The charge density \begin{equation}
n(\mathbf r)=\sum_{ai,bj}D_{ai,bj}\,\phi_{ai}(\mathbf r)\,\phi_{bj}(\mathbf r),
\label{eq:dm}
\end{equation}
with the density matrix $D_{ai,bj}=\sum_{n\mathbf k}f_{n\mathbf k}C_{ai,n\mathbf k}C^{*}_{bj,n\mathbf k}$, is a sum of products of two atom-centered functions (lattice translations implied). Products on one site (the net density) belong to that site. Products on two sites $a$ and $b$ (the overlap density) are divided between them by smooth weights along the bond axis, $w_{a|b}(\mathbf r)+w_{b|a}(\mathbf r)=1$, and each part is expanded in real spherical harmonics about its own center~\cite{koepernik1999full}, yielding Eq.~\eqref{eq:site}. The radial functions are all-electron and stored on logarithmic meshes that resolve the nucleus, with no basis-set truncation of the density itself. Only the components allowed by the site point group are nonzero and stored. For example, the lowest non-spherical component is $l=4$ at an $O_h$ site and $l=3$ at a $T_d$ site. In the Hartree solver, the Gaussian of each component carries the multipole moment of Eq.~\eqref{eq:multipole}, together with the nuclear charge for $l=0$. The difference is a short-ranged, multipole-free density whose potential follows from a radial Poisson equation.

\subhead{FPLO calculations.} The reference densities are computed with FPLO~22.00-62~\cite{koepernik1999full} in the fully relativistic four-component mode~\cite{eschrig2004relativistic}, including spin--orbit coupling, with the PBE functional~\cite{perdew1996generalized} and no spin polarization. The $\mathbf k$ mesh is $\lceil 40/|\mathbf a|\rceil\times\lceil 40/|\mathbf b|\rceil\times1$ (lattice vectors expressed in $\mathring{\mathrm A}$) and includes the $\Gamma$ point. With this mesh density, the total energy is converged to 1.3\,meV/atom, while the density reaches a relative error of $2\times10^{-5}$. The occupations are smeared with the Methfessel--Paxton scheme (width 0.005\,Ha). The self-consistent cycle is converged to a density deviation $u\le10^{-6}$ within 100 iterations and, where necessary, continued from the last density up to 300 iterations. Frames that do not converge are discarded.

\subhead{Inference and evaluation.} 
For each structure, the network predicts the site-resolved density coefficients $\mathbf C$ of all sites in one forward pass. They are decoded, projected onto zero net charge and added to the atomic reference, and the result is written to FPLO's density file. The bands are those of 1S-NSCF. FPLO performs one step starting from this density, and the Hamiltonian and overlap matrices are exported and diagonalized along $\Gamma$--M--K--$\Gamma$ (13 $\mathbf k$ points, with 40 bands on each side of the gap, 80 bands total). The reference is the self-consistent solution at the $\Gamma$ point, obtained by SCF-warm converged to $u<10^{-6}$. For the smallest cells (twist angles around 21.8$^\circ$, 28--42 atoms), it is computed on the regular $\mathbf k$ mesh used for the training bilayers. 
The bands of the 1442 supercells of Table~\ref{tab:bilayer}, sorted by band MAE, are shown in Supplementary Note~2.

\methodhead{Data availability}
The training datasets will be deposited in Zenodo upon publication of this article.

\methodhead{Code availability}
The code will be made publicly available on GitHub upon publication of this article, with an archived version deposited in Zenodo.

\methodhead{Acknowledgments}
Y.Z. was supported by the Max Planck partner lab for quantum materials. N.M., G.Z., and C.F. acknowledge financial support by the Deutsche Forschungsgemeinschaft (DFG, German Research Foundation) through the Würzburg-Dresden Cluster of Excellence ctd.qmat – Complexity, Topology and Dynamics in Quantum Matter (EXC 2147, project-id 390858490).

\methodhead{Author Contributions}
Y.Z. and N.M. initiated the project. N.M. developed codes and generated the training dataset. N.M., G.Z., C.F., and Y.Z. wrote the manuscript with input from all authors.

\methodhead{Competing interests}
The authors declare no competing interests.

\end{document}